\documentclass[lettersize,journal]{IEEEtran}
\usepackage{amsmath,amsfonts}
\usepackage{amssymb}
\usepackage{algorithmic}
\usepackage{algorithm}
\usepackage{array}
\usepackage[caption=false,font=normalsize,labelfont=sf,textfont=sf]{subfig}
\usepackage{textcomp}
\usepackage{svg}
\usepackage{stfloats}
\usepackage{url}
\usepackage{threeparttable}
\usepackage{verbatim}
\usepackage{makecell}
\usepackage{booktabs}
\usepackage{graphicx}
\usepackage{cite}
\usepackage{xr}
\DeclareUnicodeCharacter{2009}{\,}
\begin{document}

\title{\fontsize{20}{24}\selectfont Ultracompact Bends for Dense Visible Photonics on Deuterated Silicon Nitride and Oxide Platform (SiN$_x$:D--SiO$_y$:D)}

\author{Eunso~Shin\textsuperscript{$\dagger$},
        A.~Abdur~Rahman~Akib\textsuperscript{$\dagger$},
        Sam~Turkington\textsuperscript{$\dagger$},
        \mbox{Mohammad~Rabbani,}
        \mbox{Jonathan~Hu,}
        \mbox{Keith~Markham,}
        \mbox{Dakota~Gray-Boneker,}
        \mbox{Greg~Allion,}
        Jonathan~Wierer,~\IEEEmembership{Senior Member,~IEEE,}
        Fred~Kish,~\IEEEmembership{Fellow,~IEEE,}
        and Stanley~Cheung,~\IEEEmembership{Senior Member,~IEEE,}%
\thanks{Manuscript received Month DD, YYYY; revised Month DD, YYYY. The authors are with North Carolina State University, Raleigh, NC. USA (email: scheung3@ncsu.edu). (\textsuperscript{\(\dag \)})These authors contributed equally to this work. This research was developed with funding from the Defense Advanced Research Projects Agency (DARPA). The views, opinions and/or findings expressed are those of the authors and should not be interpreted as representing the official views or policies of DARPA or the U.S. Government. Approved for public release, distribution unlimited.}%
}

\markboth{Journal of \LaTeX\ Class Files,~Vol.~XX, No.~X, October~2026}%
{Shell \MakeLowercase{\textit{et al.}}: A Sample Article Using IEEEtran.cls for IEEE Journals}


\maketitle

\begin{abstract}
We demonstrate a low-temperature ($\leq$300\,$^\circ$C), back-end-of-line
(BEOL)-compatible deuterated silicon nitride and oxide (SiN$_x$:D--SiO$_y$:D)
platform for dense, low-loss photonic routing across the visible band
($\lambda$ = 400--500~nm). Deuterating the plasma-enhanced chemical vapor
deposition (PECVD) precursors shifts the residual N--H, O--H, and Si--H
vibrational overtones out of the visible, reducing material absorption by orders
of magnitude relative to conventional PECVD nitride while reducing the thermal
budget by 425\,$^\circ$C relative to high-temperature Low-Pressure Chemical Vapor Deposition (LPCVD). Because the low-temperature chemistry yields a lower core index than high-temperature stoichiometric nitride, the bend geometry rather than the material sets the achievable routing density. To enable compact routing, we compare circular, Euler, and
inverse-designed bends in high-confinement
($\Gamma_{\mathrm{SiN}} \approx$~0.87), 200-nm-thick cores, drawn over a range of radii, clothoid fractions, and widths on a common mask and characterized by cutback measurements on arrays of cascaded $90^\circ$ turns at 405, 450, and 505 nm, and demonstrate a fabrication-aware topology-optimized
$90^\circ$ bend with a measured loss of 0.0034~dB/$90^\circ$ at a 1.5-$\mu$m
radius, a $\sim$45$\times$ footprint reduction over conventional bends of
comparable loss. We further demonstrate a library of advanced passive
components---interferometers, arrayed waveguide gratings, couplers, and
splitters---at 450~nm, establishing a manufacturable route to dense
visible-$\lambda$ PICs compatible with heterogeneous GaN integration.
\end{abstract}


\section{Introduction}

\begin{figure}[!t]
\centering
\includegraphics[width=3.5in]{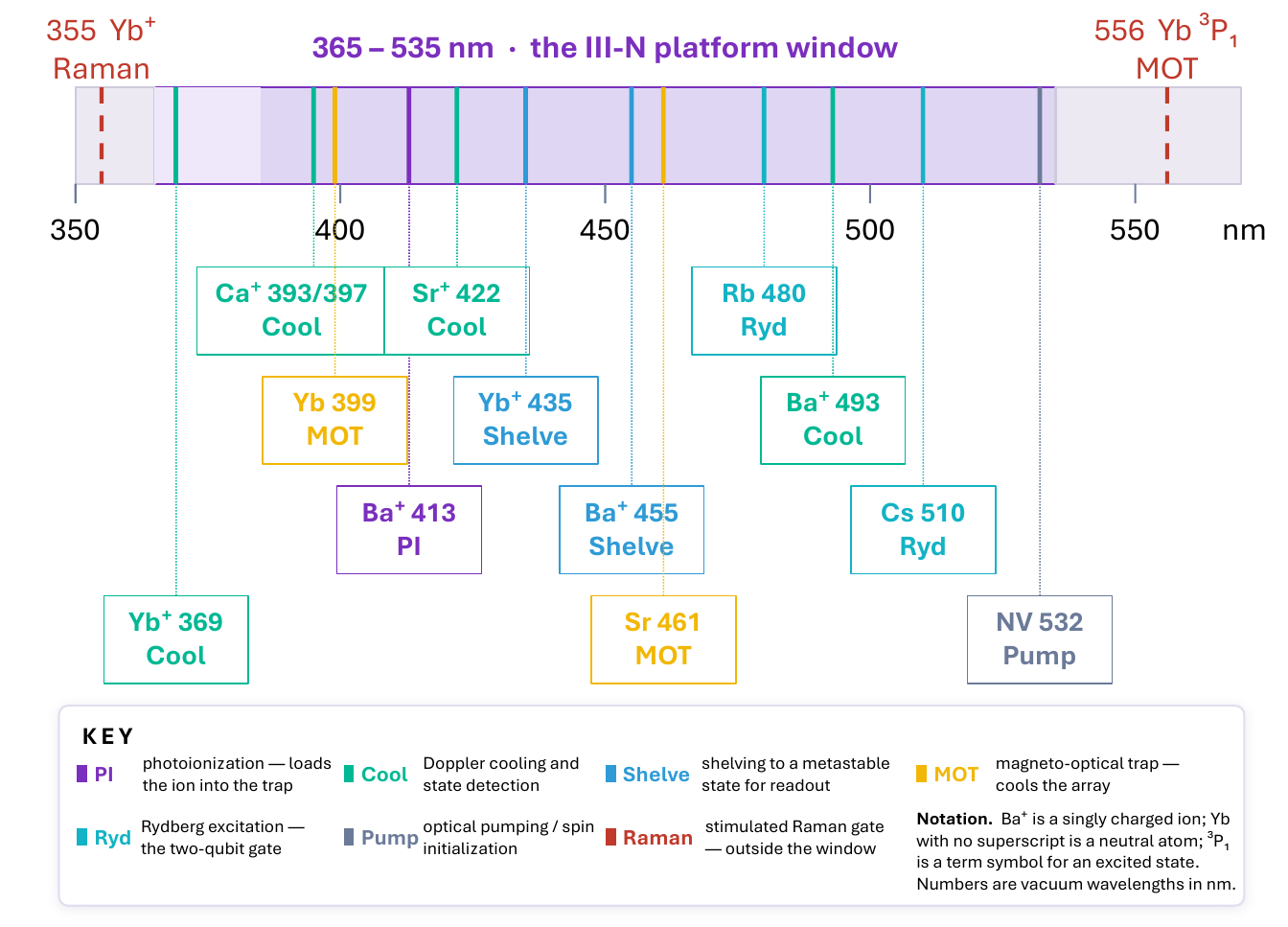}
\caption{Selected optical transitions of trapped ions, neutral-atoms, and diamond nitrogen-vacancy (NV) centers used for quantum computing, atomic clocks, and electric-field sensing, color-coded by function. Most transitions fall within the shaded 365–535 nm III-N platform window, and many cluster within the 400–500 nm operating band of the SiN$_x$:D platform demonstrated in this work, allowing several species to be addressed on a single chip through WDM routing. Transitions outside the window (Yb$^+$ Raman at 355 nm and Yb MOT at 556 nm) are shown as dashed lines.}
\label{Fig_Applications1}
\end{figure}

\IEEEPARstart{O}{ver} the past several decades, the photonic integrated circuit (PIC) market has grown substantially, driven primarily by data and telecommunications applications operating at infrared (IR) wavelengths near 1310 and 1550\,nm. While optical links built from discrete components first displaced copper over long distances, the dense integration of lasers, modulators, detectors, and advanced passive components in IR PICs has since enabled compact, scalable transceivers with aggregate bandwidths exceeding 1\,Tb/s and energy efficiencies approaching a few pJ/bit~\cite{Shekhar2024Roadmapping,Kim2026Copackaged,Lightmatter2025Passage,Fathololoumi2024HotChips,Liang2022EnergyEfficient,Samanta2026ThreeDimensional,Stojanovic2025UCIe, kish_jstqe2005, kish_jstqe2018}.  These advances are now driving optical interconnects toward ever-shorter reaches, including co-packaged optics (CPO), where copper has traditionally dominated \cite{Zhao2026SiPhOpticalIO}. While IR technologies are highly mature, photonic integration at visible wavelengths has received comparatively little attention, despite its potential to unlock a broad range of emerging applications. These include short-reach data communications \cite{Pezeshki2024,Pezeshki2025HOTI}, quantum information processing (trapped ions, neutral-atoms, and diamond color centers) shown in Fig. \ref{Fig_Applications1} ~\cite{Moody2022_IOP}, optogenetics~\cite{Sacher2019_OE}, biological sensing and spectroscopy \cite{PORCEL2019299}, augmented and virtual reality (AR/VR) technologies~\cite{Shi2025_Nature}, and underwater optical communications \cite{Zeng2017Survey}. In particular, atomic, molecular, and optical (AMO) systems operating in the visible spectrum underpin many high-precision quantum technologies~\cite{Chauhan2022_OE}. Photonic integration offers a pathway to improve the reliability, cost, footprint, and scalability of AMO systems that traditionally rely on table-top lasers and bulk optical components. 

A number of ion and neutral-atom optical transitions fall within the 369--532\,nm range, with a particularly dense clustering between 393--467\,nm, which lies within the operational bandwidth of the SiN$_x$:D platform demonstrated in this work (400--500\,nm). This spectral overlap strongly supports the motivation for developing low-loss, visible-wavelength PICs compatible with atomic and quantum photonic systems. In addition, a single SiN$_x$:D PIC platform could potentially address multiple ion species simultaneously through wavelength-division multiplexing (WDM) routing, since many transitions fall within a sufficiently narrow spectral band as shown in Fig. \ref{Fig_Applications1}. This provides a strong motivation for dense, low-loss blue-wavelength interconnects. In such dense interconnects, the waveguide bend, rather than the straight section, sets how compactly a circuit can be routed: the footprint of a 90° turn scales as the square of the bend radius, so a bend requiring 20 µm occupies two orders of magnitude more area than one requiring 2 µm, while the lateral pitch of the straight sections is limited separately by evanescent crosstalk \cite{bogaerts2018silicon}. At near-infrared wavelengths, compact low-loss bends have been studied extensively, including Euler and other curvature-varying profiles as well as inverse-designed geometries \cite{10771684,197b4f303c0f4abb9e13ae135e437873}. At visible wavelengths, by contrast, comparatively few studies have examined bends systematically, even though the shorter wavelength makes a bend more sensitive to sidewall roughness, which the bend accentuates by pushing the mode toward the outer wall \cite{Roberts2022,photonics13020175}. The bend therefore remains a key open problem for dense visible PICs.


In this paper, we focus on the waveguide bend as the limiting element for dense visible-wavelength routing, and we compare three bend families fabricated side by side on a low-loss SiN$_x$:D/SiO$_y$:D platform operating between  $\lambda$ = 400--500 nm: circular, partial Euler, and inverse-designed bends. The inverse-designed geometry was obtained by adjoint-based topology optimization of the dielectric distribution with a fabrication-aware penalty. Each family is characterized by cutback measurements on arrays of cascaded $90^\circ$ turns at 405, 450, and 505 nm, which provides an experimental basis for comparing loss against footprint. Because the platform is deposited at $T \leq 300\,^{\circ}\mathrm{C}$, these bends remain compatible with BEOL integration of GaN active devices such as lasers, modulators, and photodetectors.

\section{Compact Visible Waveguide Bends}
\label{sec:compact_visible_bends}

Compact waveguide bends are essential for dense, visible-wavelength photonic integrated circuits, but they can introduce significant excess loss as the bend radius $R_{bend}$ shrinks to the micron scale. At visible wavelengths, the guided mode is more tightly confined and therefore more sensitive to: 1) sidewall roughness, 2) curvature-induced radiation, 3) mode-mismatch from bend to straight sections, and 4) lithographic biases compared to telecom wavelengths. Conventional circular bends are simple to design, but their fixed centerline and constant curvature produce significant modal mismatch between straight and curved sections. To minimize this loss while maintaining a compact footprint, we explore both Euler and topology-optimized \(90^{\circ}\) waveguide bends operating near 450 nm. All three bend families are fabricated on the same SiN$_x$:D/SiO$_y$:D platform, which we describe first in Sec.~\ref{sec:platform}.

\subsection{Deuterated SiN$_x$:D/SiO$_y$:D Photonic Platform}
\label{sec:platform}

CMOS-compatible SiN$_x$ waveguides with SiO$_y$ claddings, deposited by high-temperature LPCVD or standard PECVD, are commonly used to achieve low optical loss. However, minimizing absorption from N--H and Si--H bonds typically requires processing temperatures above $800\,^{\circ}\mathrm{C}$~\cite{Blasco2024_JLT,Cheung2020_OFC,Cheung2020_JLT}, which exceeds the $300$--$500\,^{\circ}\mathrm{C}$ back-end-of-line (BEOL) budget imposed by active materials such as III-nitrides. To remain within this budget, our group developed a SiN$_x$:D/SiO$_y$:D platform based on deuterated precursors, which suppresses hydrogen-related absorption while being deposited at $T \leq 300\,^{\circ}\mathrm{C}$~\cite{Markham2025_APL,Rabbani:26,Shin:26,Akib:26,Shin2026_Sum,Akib:26_cleo}. The deuterated oxide (SiO$_y$:D) and nitride (SiN$_x$:D) films were deposited by PECVD at $T = 300\,^{\circ}\mathrm{C}$ using deuterated silane (SiD$_4$) and ammonia (ND$_3$). The films were designed for a large transparency window in the visible (400--500\,nm) and low compressive stress (0--100\,MPa). The fabrication process of the waveguides begins with the deposition of a $2$-$~\mu\mathrm{m}$-thick deuterated silicon oxide (SiO$_y$:D) as the lower cladding layer (LCL) on a double-side-polished 4-inch Si (100) wafer. The deposited SiO$_y$:D layer was subsequently planarized by chemical--mechanical polishing (CMP) and cleaned using dilute ammonium hydroxide and hot N‑methyl‑2‑pyrrolidone (NMP) sonication. The SiN$_x$:D waveguide core was subsequently deposited using deuterated silane (SiD$_4$) and ammonia (ND$_3$) gases. We explored three SiN core thickness variants consisting of  213, 307, and 432 nm. These wafers were then patterned by i-line stepper photolithography and etched using fluorine-based reactive ion etching (RIE). The wafers were cleaned post-etch using hot NMP sonication and oxygen plasma. A $2$-$~\mu\mathrm{m}$-thick SiO$_y$:D upper cladding layer (UCL) was deposited by PECVD using the same process as the LCL deposition. The fabrication method and film properties were discussed in detail in our previous work~\cite{Markham2025_APL}. The wafers were then diced into 10 mm squares and facet-polished for testing. The TE propagation losses of the 200 nm core waveguide for $\lambda$ = 405--505 nm were measured to be $\alpha$ = 1.76--3.78 dB/cm, across widths $w_{spiral}$ = 500, 750, and 1000 nm using the cutback method~\cite{Shin:26,Rabbani:26}.   
\subsection{Circular and Euler Bends}
\label{subsec:circular_euler_bends}

\begin{figure}[!t]
\centering
\includegraphics[width=3.4in]{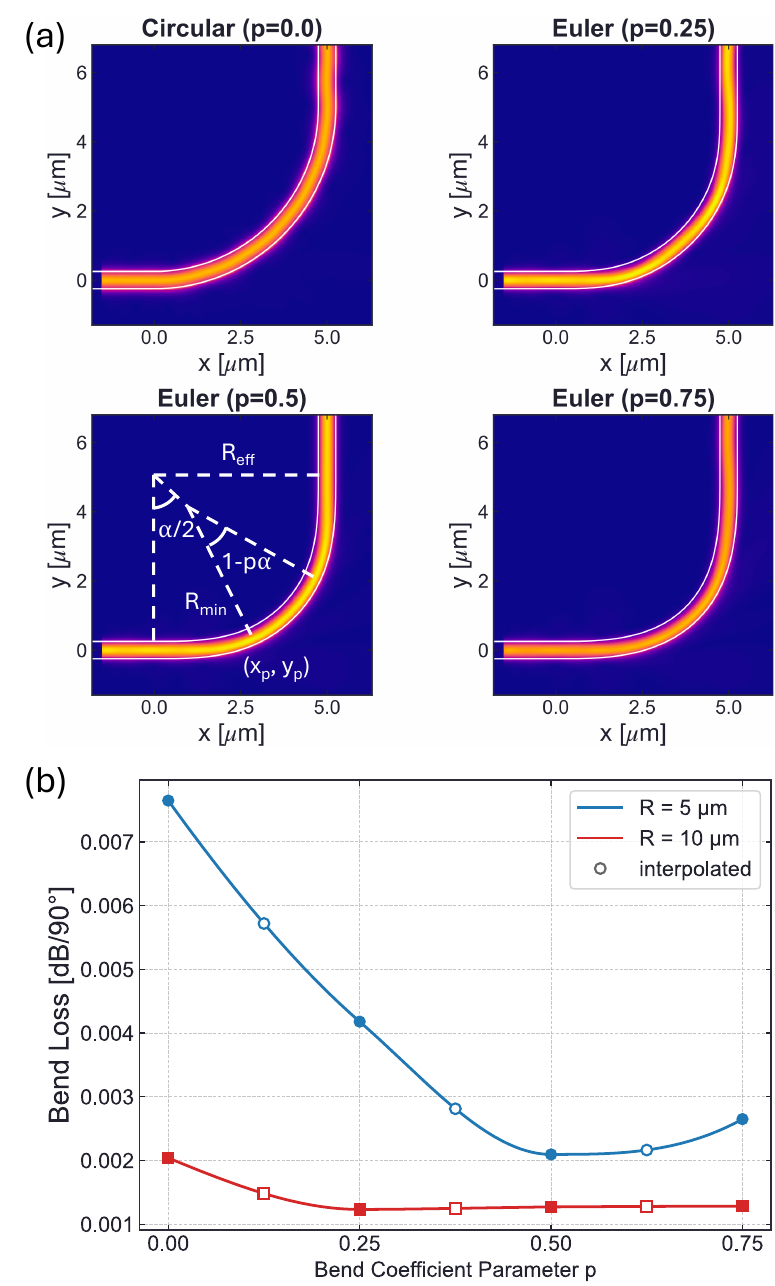}
\caption{(a) 3D-FDTD field profile simulations of circular (p = 0) and Euler bends (p = 0.25, 0.5, 0.75) at $\lambda$ = 450 nm where waveguide width and height are w = 500 nm and t = 200 nm, respectively. (b) Simulated bend loss per 90°, where solid and open markers denote computed and interpolated values, respectively.}
\label{Fig_EulerSim}
\end{figure}

Circular and Euler bends were designed as conventional reference structures for comparison with the topology-optimized bend. The devices were implemented on the same deuterated SiN platform and evaluated for multiple waveguide widths $w$ and bend radii $R$. The primary difference between the two bends is the variation of curvature along the propagation path, as illustrated in Fig. \ref{Fig_EulerSim}a. A circular bend possesses a constant radius \(R\), and therefore a constant curvature throughout the bend: $\kappa = 1/R$. At the interface between the straight waveguide and the circular section, the curvature changes abruptly from zero to \(1/R\). For small bend radii, this abrupt transition can increase modal mismatch and curvature-induced radiation loss. In contrast, an Euler bend introduces a gradual curvature transition between the straight and curved waveguide sections \cite{197b4f303c0f4abb9e13ae135e437873,Sun2022,Vogelbacher2019,Fujisawa2017}. For an ideal Euler section, the curvature increases approximately linearly with propagation distance \(s\) defined as $\kappa(s)=s/{A^{2}}$ where \(A\) determines the rate of curvature variation. This gradual change allows the guided mode to adapt more smoothly to the bend and can reduce the transition loss associated with a conventional circular geometry. The coordinates of a circular and Euler bend can be constructed with scaled Fresnel integrals such that \cite{Vogelbacher2019,Fujisawa2017}:
\begin{equation}
x(s) = \int_{0}^{s} \cos(t^2 / 2R_0^2) dt 
\end{equation}
\begin{equation}
y(s) = \int_{0}^{s} \sin(t^2 / 2R_0^2) dt,
\end{equation}
where $s$ describes the normalized path length and $R_0$ is a radius. The Euler curve can occupy a portion of a circular bend by the bend coefficient parameter $p$ such that the radius of curvature $R_p$ at $(x_p, y_p)$ is described by $R_p = R_0 / (2 \sqrt{p\alpha / 2})$ where $p\alpha$ is the bend angle of the Euler portion as shown in Fig. \ref{Fig_EulerSim}a. For \(p=0\), the geometry reduces to a conventional circular bend, whereas increasing \(p\) increases the contribution of the Euler transition to the overall bend. Fig. \ref{Fig_EulerSim}a and Fig. \ref{Fig_EulerSim}b illustrate the difference between the circular (\(p=0\)) and Euler (\(p>0\)) geometries. Table \ref{tab:geometry} summarizes the resulting partial-Euler geometries at fixed end points, listing the minimum radius of curvature and the normalized path length for each Euler fraction $p$. To evaluate the influence of bend radius on loss, 3D-FDTD simulations were performed at a wavelength of $\lambda =$ 450 nm for two radii (R = 5, 10 $\mu$m) with waveguide width and height of $w$ = 500 nm and $t$ = 200 nm. The refractive indices used are based on the experimentally extracted dispersion coefficients from the Sellmeier model where $n_{SiN:D}$ = 1.883 and $n_{SiO2:D}$ = 1.551 \cite{sellmeier1871, fujiwara2007}.

Fig. \ref{Fig_EulerSim}a shows a comparison of the propagating field profile for circular ($p =$ 0) vs. various Euler bends with bend coefficient parameter $p =$ 0.25, 0.50, 0.75. From Fig. \ref{Fig_EulerSim}a, it is observed that circular bends can excite higher-order modes due to the abrupt transition at the bend-to-straight interface. Euler bends do not exhibit this behavior with varying $p$ values because the gradual curvature transition reduces the abrupt modal perturbation at the bend-to-straight interface. This provides improved transmission, particularly for compact bend radii as shown in Fig. \ref{Fig_EulerSim}b. In addition, Fig. \ref{Fig_EulerSim}b shows the simulated bend loss per $90^\circ$ as a function of the bend-coefficient parameter $p$ for two bend radii, $R = 5~\mu\mathrm{m}$ and $R = 10~\mu\mathrm{m}$, with filled markers denoting directly computed points and open markers the interpolated values. For the tighter $R = 5~\mu\mathrm{m}$ bend the loss is strongly sensitive to $p$: it falls monotonically from ${\sim}7.6 \times 10^{-3}~\mathrm{dB/90^\circ}$ at $p = 0$ to a minimum of ${\sim}2.1 \times 10^{-3}~\mathrm{dB/90^\circ}$ near $p \approx 0.5$---a roughly $3.6\times$ reduction---before rising again toward ${\sim}2.6 \times 10^{-3}~\mathrm{dB/90^\circ}$ at $p = 0.75$, yielding the characteristic shallow U-shape of an optimized curvature profile. The $R = 10~\mu\mathrm{m}$ bend is both intrinsically lower in loss and far less
sensitive to $p$, decreasing from ${\sim}2.0 \times 10^{-3}~\mathrm{dB/90^\circ}$ at $p = 0$ to a broad, nearly flat minimum of ${\sim}1.2$--$1.3 \times 10^{-3}~\mathrm{dB/90^\circ}$ for $p \gtrsim 0.25$. The corresponding curves, together with the equivalent calculation at $R_{\rm eff} = 1.5\ \mu$m for the topology-optimized bend, are given in Supplementary Note IV.

\begin{table}[t]
 \centering\caption{Partial-Euler geometry at fixed end points.}\label{tab:euler}
 \begin{tabular}{cccc}\hline
 $p$ & $R_{min}/R_{eff}$ & $R_{min}$ ($\mu$m)$^a$ & $L/R_{eff}$\\\hline
 0 & 1.000 & 1.50 & 1.571\\
 0.25 & 0.832 & 1.25 & 1.633\\
 0.50 & 0.706 & 1.06 & 1.664\\
 0.75 & 0.610 & 0.92 & 1.677\\
 1.00 & 0.535 & 0.80 & 1.680\\\hline
 \end{tabular}\par\smallskip
 {\footnotesize $^a$For $R_{eff}=1.5\mu m$.}
 \label{tab:geometry}
\end{table}

The larger radius suppresses radiation and mode-mismatch loss, leaving little to recover through curvature shaping, whereas the tighter bend benefits substantially from redistributing the curvature so that the peak local curvature and the associated mode mismatch at the bend transitions are reduced. The existence of a non-trivial optimum, rather than a monotonic improvement with increasing $p$, reflects the competing trade-off between smoothing the curvature transitions and tightening the effective minimum radius in the central portion of the bend. Across the full range, all values remain below $8 \times 10^{-3}~\mathrm{dB/90^\circ}$, confirming that
bend-induced loss is a negligible contributor to the total device loss for both geometries once $p$ is optimized. These circular and Euler structures provide conventional baselines for evaluating the performance of the topology-optimized bend. 

\subsection{Adjoint-based topology optimization of inverse-designed bends}
\label{subsec:inverse_bend}

\begin{figure*}[t]
    \centering
    \includegraphics[width=\textwidth]{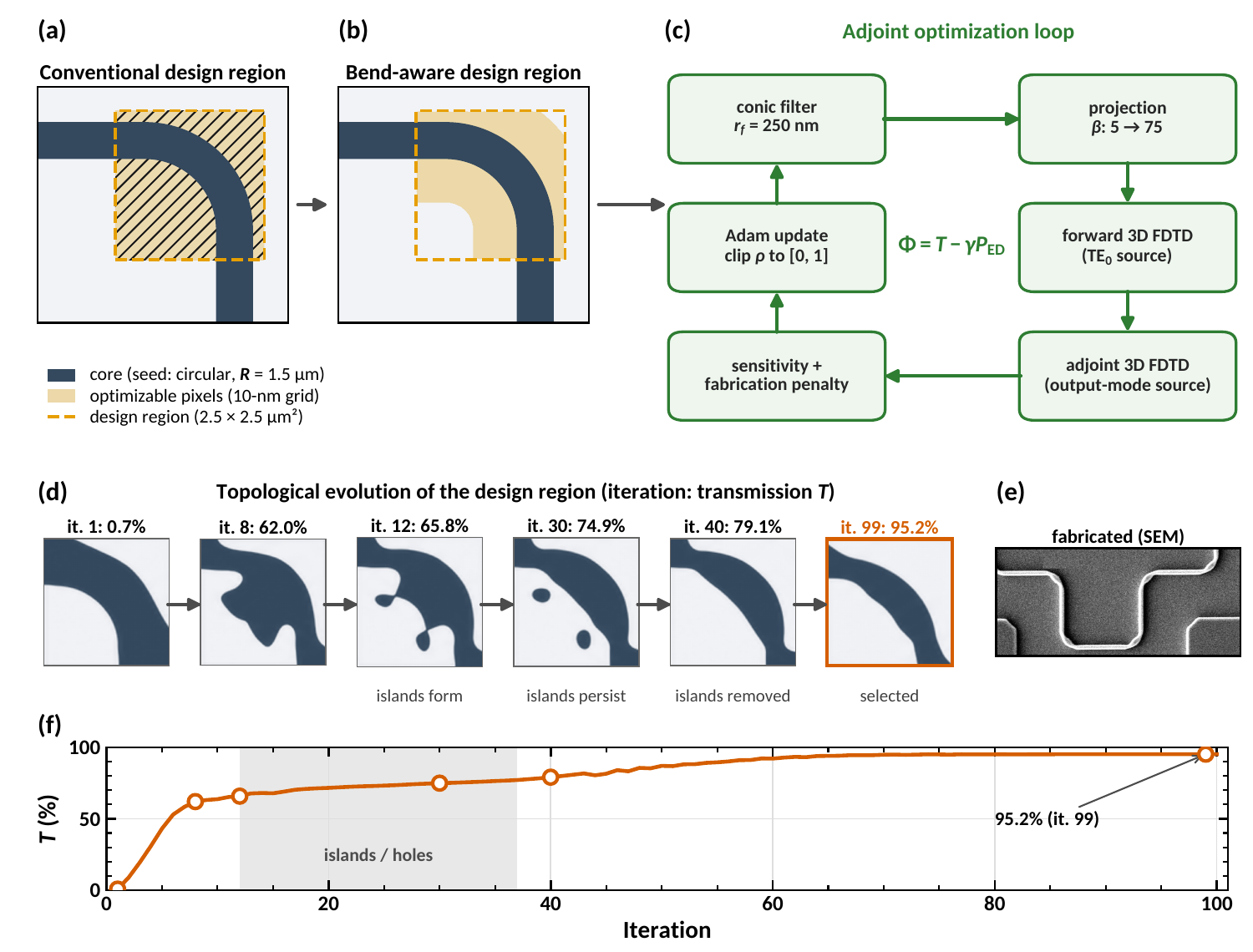}
    \caption{
    Adjoint-based topology optimization of the compact bend.
    (a) Conventional square design region surrounding the circular
    seed. (b) Bend-aware design region used here, with free density
    variables restricted to the region following the optical path.
    (c) Optimization loop comprising density filtering and projection,
    forward and adjoint electromagnetic simulations, sensitivity
    evaluation, and an Adam update.
    (d) Geometry evolution at selected iterations, annotated with
    the calculated fundamental-TE-mode transmission.
    (e) Scanning electron micrograph of fabricated bends.
    (f) Transmission versus iteration; the design selected at
    iteration 99 reaches 95.2\% in the optimization model.
    }
    \label{fig:method}
\end{figure*}

Pushing the state-of-the-art in dense visible-$\lambda$ PICs requires waveguide bend radii much smaller than what circular and Euler designs can provide and is constrained by photolithography resolution. In this section, we outline an inverse design methodology to demonstrate the smallest \(90^{\circ}\) radial bend ($R =$ 1.5 $\mu$m) operating at $\lambda =$ 450 nm fabricated on an i-line GCA stepper. The methodology is outlined in Fig. \ref{fig:method}c. The simulation started with a \(4.5~\mu\mathrm{m}\times4.5~\mu\mathrm{m}\) region with a standard circular bend radius of $R =$ 1.5 $\mu$m as shown in Fig. \ref{fig:method}a,\,b. Instead of optimizing the entire region, design variables were restricted to a bend-aware window (\(2.5~\mu\mathrm{m}\times2.5~\mu\mathrm{m}\)) around the expected \(90^{\circ}\) propagation path as shown in Fig. \ref{fig:method}a,\,b. The bend-aware window was discretized using \(10~\mathrm{nm}\) pixels. This reduces the search space and suppresses disconnected or fabrication-sensitive features. The optimization was also constrained to a \(250~\mathrm{nm}\) minimum feature size. A fundamental-mode source was used to excite the input waveguide, and a mode-expansion monitor evaluated the output transmission.

The geometry is represented by a continuous density field \(\rho(\mathbf r)\in[0,1]\), where \(\rho=1\) and \(\rho=0\) represent the core and cladding, respectively. To suppress sub-resolution features, the density was spatially filtered as:

\begin{equation}
    \tilde{\rho}(\mathbf{r}) =
    \int_{\Omega_d}
    W(\mathbf{r}-\mathbf{r}')
    \rho(\mathbf{r}')
    d\mathbf{r}',
    \label{eq:density_filter}
\end{equation}

\noindent where \(W\) is the smoothing kernel and \(\Omega_d\) is the design domain. The filter radius was set to \(r_f=250~\mathrm{nm}\). The filtered density was then projected toward a binary material distribution using

\begin{equation}
    \bar{\rho} =
    \frac{
    \tanh(\beta\eta)+
    \tanh[\beta(\tilde{\rho}-\eta)]
    }
    {
    \tanh(\beta\eta)+
    \tanh[\beta(1-\eta)]
    },
    \label{eq:projection}
\end{equation}

\noindent where \(\eta\) is the projection threshold and \(\beta\) controls boundary sharpness. The value of \(\beta\) was gradually increased from 5 to 75 during optimization. The projected density was then mapped to the material permittivity as:

\begin{equation}
    \epsilon_r(\mathbf{r}) =
    \epsilon_{\mathrm{clad}}
    +
    \bar{\rho}(\mathbf{r})
    \left(
    \epsilon_{\mathrm{core}}-\epsilon_{\mathrm{clad}}
    \right).
    \label{eq:eps_interp}
\end{equation}

\noindent An erosion--dilation penalty \(P_{\mathrm{ED}}\) was included to suppress narrow bridges, holes, and other fabrication-sensitive features in the optimization objective function such that:

\begin{equation}
    \Phi(\rho)=T(\rho)-\gamma P_{\mathrm{ED}}(\rho),
    \qquad
    T(\rho)=\sum_m |a_m^-|^2,
    \label{eq:fom}
\end{equation}

\noindent where \(a_m^{-}\) is the transmitted amplitude of output mode \(m\). The optimization remained constrained by Maxwell's equations,

\begin{equation}
    \nabla\times\nabla\times\mathbf{E}
    -
    \omega^2\mu_0\epsilon_0
    \epsilon_r(\rho)\mathbf{E}
    =
    -i\omega\mu_0\mathbf{J}.
    \label{eq:maxwell_constraint}
\end{equation}

\noindent The objective gradient was then calculated using an adjoint/auto-gradient formulation described as:

\begin{multline}
    \frac{\partial \Phi}{\partial \rho(\mathbf{r})}
    =
    -\omega^2\mu_0\epsilon_0
    \left(
    \epsilon_{\mathrm{core}}-\epsilon_{\mathrm{clad}}
    \right) \\
    \times \mathrm{Re}
    \left[
    \mathbf{E}(\mathbf{r})\cdot
    \mathbf{E}_{\mathrm{adj}}(\mathbf{r})
    \right]
    \frac{\partial \bar{\rho}}{\partial \rho}
    -
    \frac{\partial P_{\mathrm{ED}}}{\partial \rho}.
    \label{eq:adjoint_sensitivity}
\end{multline}

\noindent The first term represents the electromagnetic sensitivity from the forward and adjoint fields, while the second accounts for fabrication robustness. The density was updated using the Adam optimizer over 100 iterations while progressively increasing the projection strength. The evolution of the topology optimized bend is shown and discussed in Supplementary Note IV. Fig.~\ref{fig:method}d,f show the geometry and transmission throughout optimization. The reported transmission increases from 0.7\% at the first recorded iteration to 62.0\% at iteration 8 and 79.1\% at iteration 40. Intermediate islands and voids disappear as the density evolves and the projection sharpens. Increasing the boundary sharpness coefficient \(\beta\) gradually converts the smooth density distribution into a nearly binary geometry, while filtering and the erosion--dilation penalty suppress sub-resolution features. The design selected at iteration 99 reaches 95.2\% transmission in the optimization model. The final structure therefore balances modal transmission with the fabrication constraints of the GCA stepper.

\begin{figure}[!t]
\centering
\includegraphics[width=3.2in]{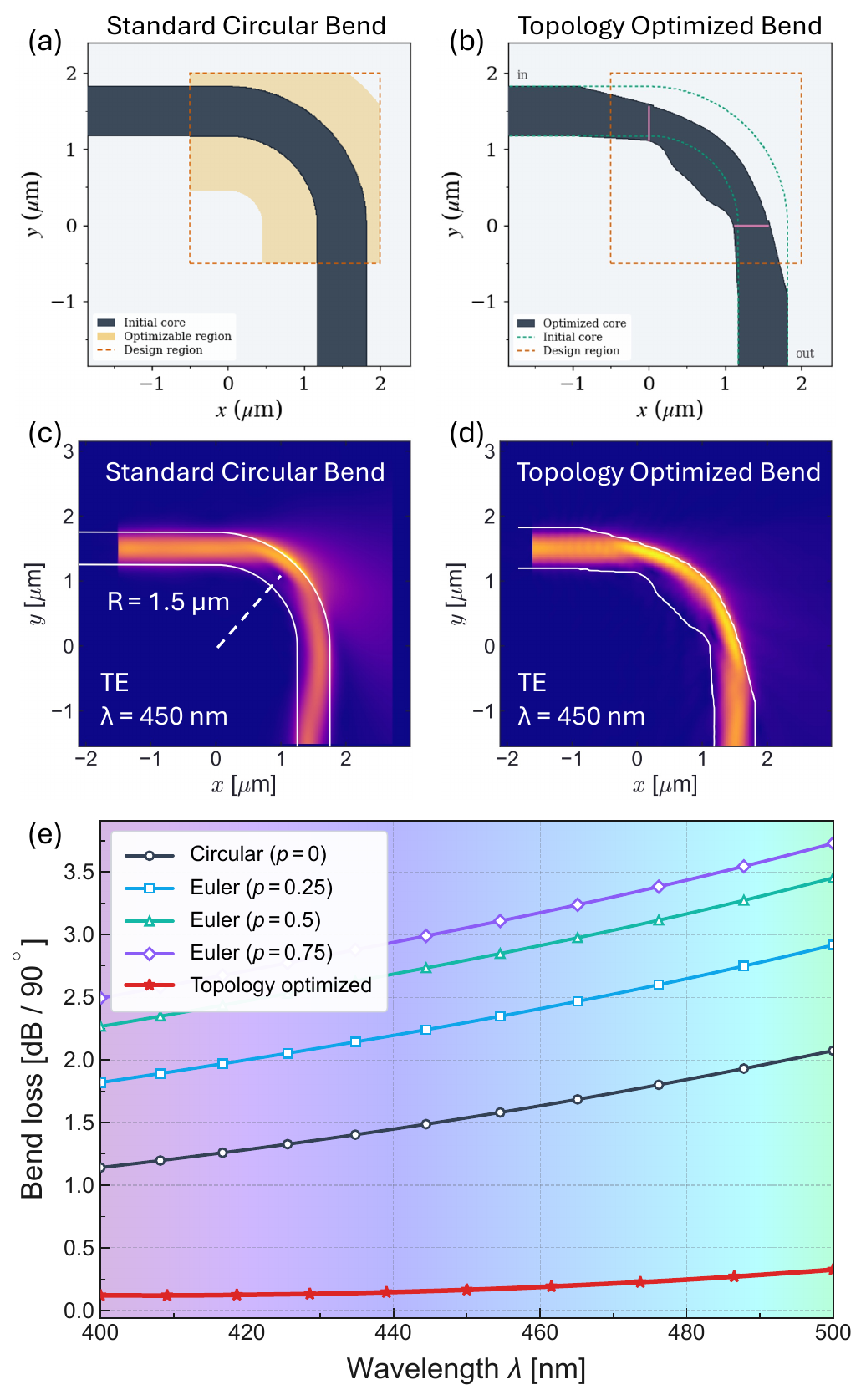}
\caption{A comparison of circular vs. topology optimized bends starting with a radius of $R =$ 1.5 $\mu$m. (a) Standard circular bend with optimization region (shaded) and design region (dashed boundary) that constrains the optimization. (b) Topology optimized bend obtained upon convergence, overlaid on circular bend (dotted blue outline) to illustrate resulting deviation. (c) and (d) Corresponding simulated field distributions for circular and optimized bends with waveguide boundaries superimposed as white contours. (e) Bend loss comparison of circular vs. Euler vs. topology optimized over a 100 nm bandwidth.}
\label{Fig_comparisonCircularEuler}
\end{figure}

Fig.~\ref{Fig_comparisonCircularEuler} summarizes the design and performance of an inverse-designed $90^\circ$ waveguide bend at $R = 1.5~\mu\mathrm{m}$ and
benchmarks it against conventional circular and Euler bends across the blue band
($\lambda = 400$--$500~\mathrm{nm}$, TE). Fig.~\ref{Fig_comparisonCircularEuler}a and b pose the
optimization problem: beginning from a circular core within a fixed square
design region, the optimizable region is reshaped by topology optimization into
a non-circular core whose walls are locally widened and whose guiding path is
redistributed to steer the mode adiabatically from the input to the output port.


The physical consequence is evident in the simulated field-intensity maps of
Fig.~\ref{Fig_comparisonCircularEuler}c and d: in the standard $R = 1.5~\mu\mathrm{m}$ circular bend the
mode is centrifugally displaced toward the outer sidewall and sheds a pronounced
radiation tail into the cladding, whereas the topology-optimized core confines
and guides the field around the corner with markedly suppressed outward leakage,
the reshaped core boundary (white contour) tracking the deformed mode. Quantitatively, Fig.~\ref{Fig_comparisonCircularEuler}e shows that this translates into an order-of-magnitude
reduction in bend loss: the optimized bend stays within
${\approx}0.12$--$0.32~\mathrm{dB/90^\circ}$ over the full range, compared with
${\approx}1.14$--$2.08~\mathrm{dB/90^\circ}$ for the circular bend and
${\approx}1.8$--$3.7~\mathrm{dB/90^\circ}$ for the Euler family. For every
geometry the loss increases monotonically toward longer wavelengths, consistent
with the weaker modal confinement and larger evanescent extent of the
guided mode at longer wavelengths. Notably, the Euler bends are counterproductive in this
tight-radius regime---loss rises monotonically with the Euler coefficient $p$,
and every Euler variant underperforms the plain circular bend---because, at a
fixed $1.5~\mu\mathrm{m}$ footprint, redistributing curvature to soften the entry
and exit transitions necessarily tightens the minimum local radius in the
central section, and at such small radii the radiation loss is
super-exponentially sensitive to that minimum radius. Topology optimization
sidesteps this trade-off by exploiting the full two-dimensional freedom of the
core boundary rather than a single curvature parameter, yielding a bend that is
simultaneously compact and low-loss and thus well suited to dense visible-$\lambda$
photonic routing.

\section{Circular, Euler, and Topology-Optimized Bend Loss Measurements}
\subsection{Circular and Euler Bend Loss Measurements}
\label{subsec:circ_euler}

Circular and Euler bends were fabricated with core thicknesses of $t$ = 200, 300 and 400 nm and design widths of $w$ = 500, 750, and 1000 nm. The actual fabricated widths were measured to be $w$ = 350, 560, and 790 nm. Circular bends were designed with radii of $R_{circular}$ = 5, 10, and 20 $\mu\mathrm{m}$ and Euler bends with radius $R_{euler}$ = 5 and 10 $\mu\mathrm{m}$, where the radius is defined as the minimum radius of curvature of the circular section. Each spiral test structure is terminated at both input/output ports with a waveguide width of $w_{in/out}$ = 1000 nm. A taper length of $L_{taper} = 100 \,\mu m$ is employed for waveguide transitions between $w_{in/out}$ and $w_{bend}$. Three QPhotonics lasers (QFLD-405-20S, QFLD-450-10S, QFLD-505-10S) with emission wavelengths of $\lambda$ = 405, 450, 505 nm respectively were used to characterize the optical waveguide loss over a 100 nm bandwidth. The laser source was coupled into an anti-reflection (AR) coated polarization maintaining (PM) lensed optical fiber (spot size = 5 $\mu m$, working distance = 10 $\mu m$) from OZ Optics. The PM lensed fiber was mounted on a fiber rotator followed by a wire grid polarizer (Thorlabs WP25M-VIS) to determine optimum TE/TM transmission. Once the fiber rotator was set, the fiber was then coupled into the facet-polished waveguide for insertion loss measurements. Output light was measured with the same lensed PM optical fiber and detected with a Newport 2936-R measurement unit outfitted with a UV-enhanced silicon detector (818-UV-L-FC/DB) over a 1000 s acquisition window at a 0.1 s sampling interval. Bend loss was measured using a cutback method in which the number of bends was varied. For $R_{circular}$ = 10, 20~$\mu\mathrm{m}$ and $R_{euler}$ = 10~$\mu\mathrm{m}$, the circular- and Euler-bend devices contain 232, 680, 1128, and 1576 bends in total, whereas for $R_{circular}$ = $R_{euler}$ = 5~$\mu\mathrm{m}$, they contain 40, 72, 104, and 136 bends. All devices are composed of identical 90$^\circ$ bends connected by straight waveguides with the taper structure. A small number of devices were excluded from the analysis because facet chipping, identified by optical inspection, or waveguide discontinuities, visible in top-down imaging, prevented a reliable cutback fit. As shown in Supplementary Note III, the loss per bend at $R_{euler}$  =  10~$\mu\mathrm{m}$  does not decrease monotonically with the Euler-bend parameter $p$. For a 300~nm core thickness and a 500~nm design width, every Euler bend outperforms the corresponding circular bend. The circular bend ($p = 0$) exhibits a loss of 0.0147~dB/90$^\circ$, whereas the bends with $p = 0.25$, 0.50, and 0.75 exhibit 0.0019, 0.0054, and 0.0039~dB/90$^\circ$, respectively, with the minimum occurring at $p = 0.25$. 

The same trend is observed for the other core thicknesses measured at this radius: for a 500~nm width, increasing $p$ from 0 to 0.25 reduces the loss from 0.0017 to 0.0006~dB/90$^\circ$ at a thickness of 200~nm and from 0.0058 to 0.0016~dB/90$^\circ$ at a thickness of 400~nm. We attribute this optimum to a competition between two contributions that respond to $p$ in opposite directions. Increasing $p$ removes the curvature discontinuity at the junction between the straight and curved sections, suppressing the mode-mismatch loss, which is incurred once per junction and is independent of the arc length. At the same time, the path length of an Euler bend is $(1 + p)$ times that of a circular bend of the same radius. Once $p$ is large enough to eliminate the junction discontinuity, further increases in $p$ only lengthen the path, and the total loss therefore increases. 

\begin{figure}[!t]
\centering
\includegraphics[width=3.3in]{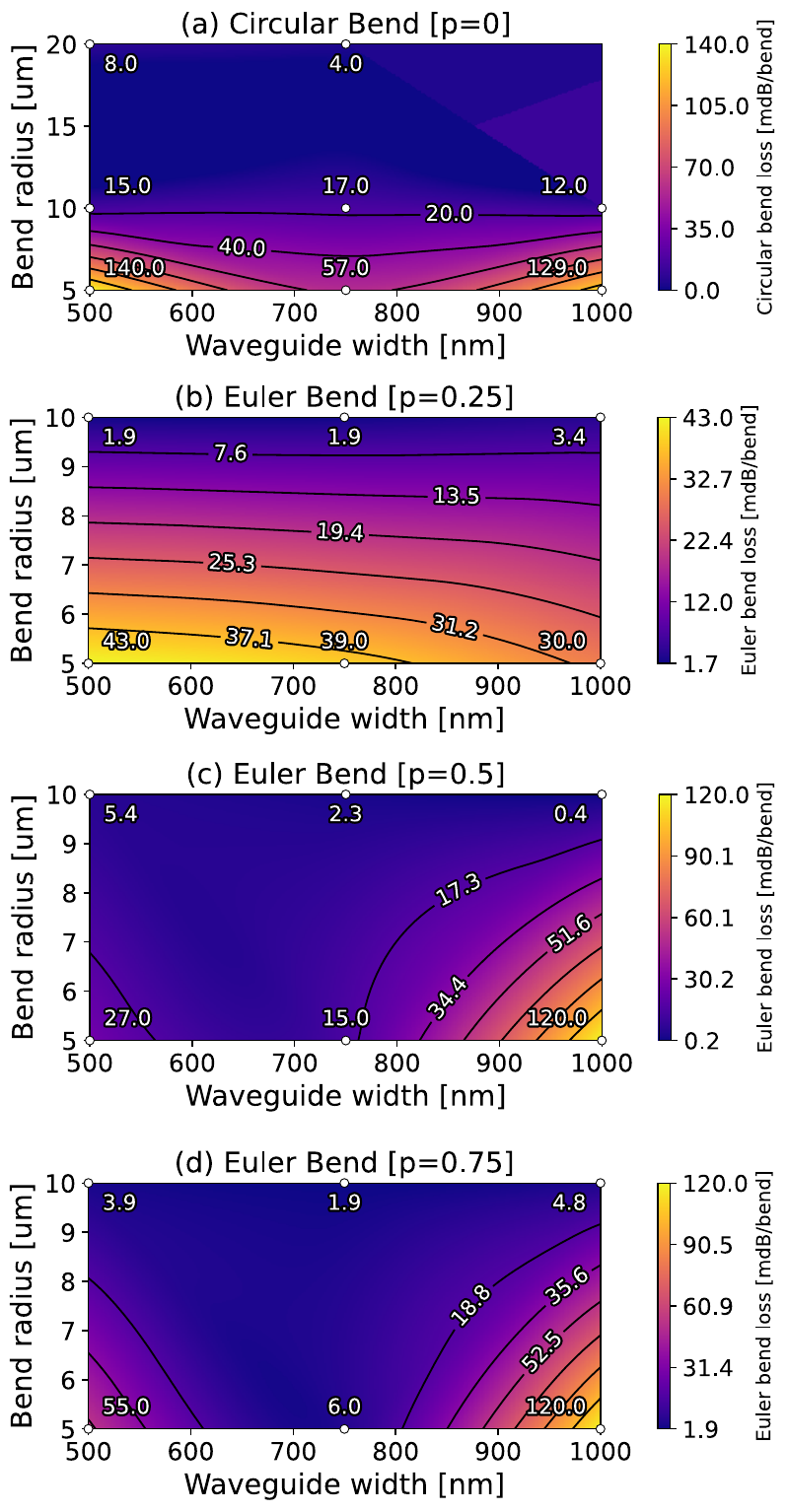}
\caption{Bend loss as a function of waveguide width and bend radius, measured for TE-polarized light at 450 nm with a core thickness of 300 nm. (a) Circular bends ($p$ = 0) at bend radii of 10 and 20 $\mu\mathrm{m}$. (b)--(d) Euler bends with $p$ = 0.25, 0.5, and 0.75, at bend radii of 5 and 10 $\mu\mathrm{m}$. White circle markers indicate the measured loss per bend.  }
\label{Fig_contour_candE}
\end{figure}

Fig.~\ref{Fig_contour_candE} maps the loss per bend as a function of waveguide width and bend radius for the 300~nm core, comparing the circular bend ($p = 0$) with Euler bends of $p$ = 0.25, 0.50, and 0.75. For the circular bend with a 500~nm width (Fig.~\ref{Fig_contour_candE}a), the loss decreases from 0.0147~dB/90$^\circ$ at $R_{circular}$ = 10~$\mu\mathrm{m}$ to 0.0083~dB/90$^\circ$ at $R_{circular}$ = 20~$\mu\mathrm{m}$, consistent with reduced radiation leakage at larger radii. At $R_{euler}$ = 10~$\mu\mathrm{m}$, every Euler bend outperforms the circular bend at every measured width. The circular bend exhibits losses of 0.0147, 0.0173, and 0.0124~dB/90$^\circ$ at widths of 500, 750, and 1000~nm, respectively, whereas the Euler bends range from 0.0004 to 0.0054~dB/90$^\circ$ across the same widths and all three values of $p$. The improvement is largest at the narrowest width, where the loss decreases by a factor of 7.7, from 0.0147~dB/90$^\circ$ at $p = 0$ to 0.0019~dB/90$^\circ$ at $p = 0.25$.

\subsection{Topology-Optimized Bend Loss Measurements}

\begin{figure*}[!t]
    \centering
    \includegraphics[width=7in]{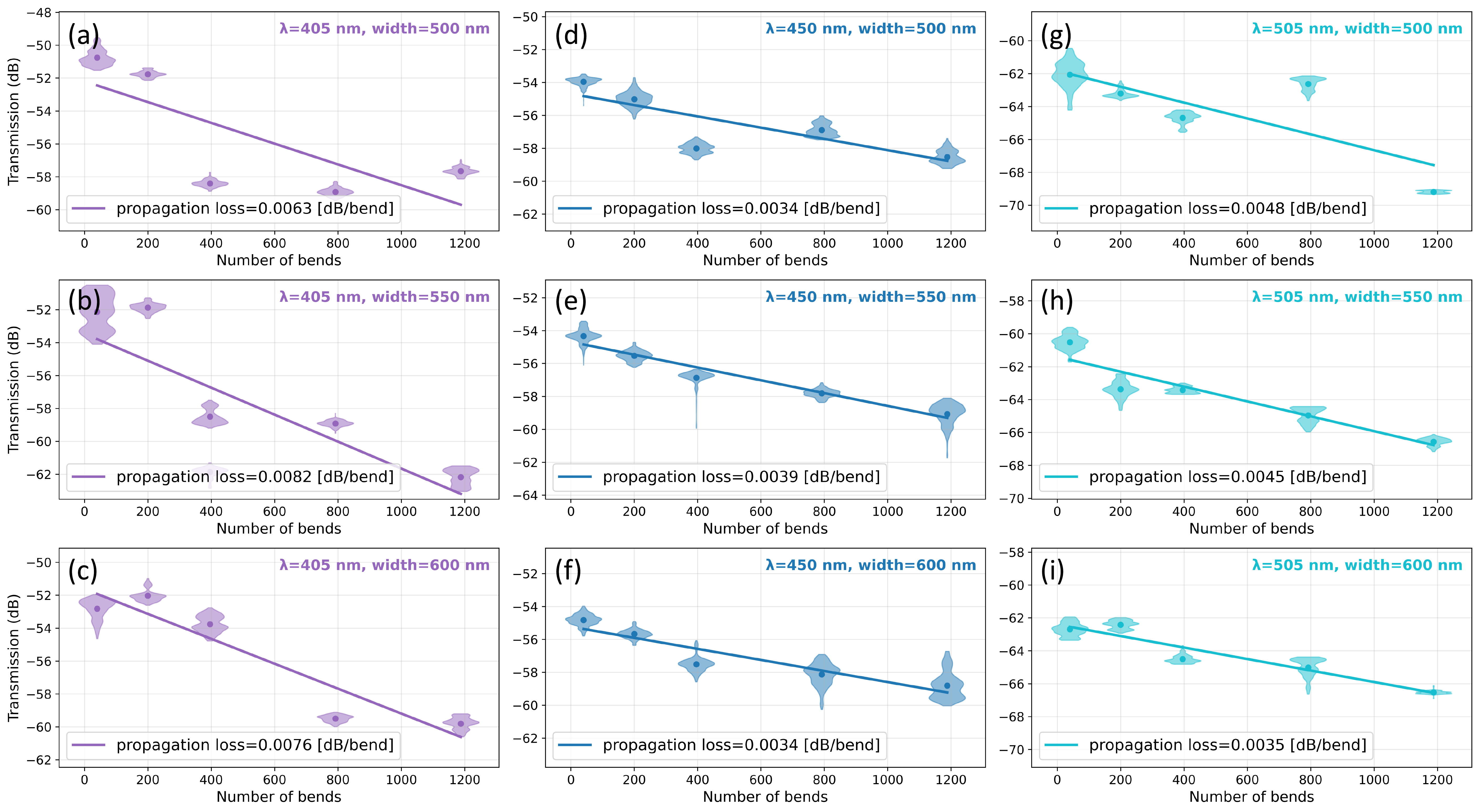}
    \caption{Cutback measurements for topology-optimized bends with thickness $t$ = 200 nm at widths $w$ = 500, 550, 600 nm: (a)--(c) $\lambda$ = 405 nm, (d)--(f) 450 nm, and (g)-(i) 505 nm.}
    \label{fig:topology_setup}
\end{figure*}

We fabricated topology-optimized bends with a bend radius of $R_{optimized} \approx 1.5\, \mu\mathrm{m}$, core thicknesses of
$t$~=~200, 300, and 400~nm and design widths of $w$~=~500, 550, and
600~nm. Transmission of the optimized bends was recorded using the same
measurement system described in the previous section; the fiber and laser setups were identical to those in Sec.~\ref{subsec:circ_euler}. The
optimized-bend test structures contained 40, 200, 396, 792, or 1188
90$^\circ$ bends, with straight tapered waveguide sections at both ends. Fig. \ref{fig:topology_setup} shows the cutback measurements for structures with $t$ = 200 nm over different wavelengths ($\lambda$ = 405, 450, and 505 nm) and widths ($w$ = 500, 550, 600 nm). Averaged over the three widths, the loss per bend is 0.0074~dB/90$^\circ$
at 405~nm, 0.0036~dB/90$^\circ$ at 450~nm, and 0.0043~dB/90$^\circ$ at
505~nm; the wavelength dependence is therefore non-monotonic, with a
minimum at 450~nm. This minimum is expected, since the optimization
algorithm targets the lowest propagation loss at the design wavelength of
450~nm. At 405 and 505~nm, a residual mode mismatch between the fixed
curvature profile and the wavelength-dependent guided mode introduces
additional junction and radiation loss. Nevertheless, despite being
optimized at a single wavelength, the bend retains a loss below
0.009~dB/90$^\circ$ across the entire measured 405--505~nm range, so its
low-loss bandwidth extends well beyond the design point. At 450~nm, the
loss per bend varies by less than 0.0005~dB/90$^\circ$ across the
500--600~nm design widths; at 505~nm, a weak monotonic decrease with
width is observed, from 0.0048 to 0.0035~dB/90$^\circ$, consistent with
the reduced modal overlap with the sidewalls in wider waveguides; and at
405~nm, no systematic width dependence is present. The loss per bend also depends on core thickness, as shown in
Table~\ref{tab:optimal_bends}. Averaged over the three design widths, it
is 0.0036~$\pm$~0.0003, 0.0040~$\pm$~0.0018, and 0.0049~$\pm$~0.0008~dB/90$^\circ$
for core thicknesses of 200, 300, and 400~nm, respectively, so the mean
loss increases monotonically with thickness. The 400~nm core exhibits a
higher loss than the 200~nm core at every design width, by 0.0006 to
0.0020~dB/90$^\circ$. The 300~nm core, however, ranges from 0.0022 to
0.0057~dB/90$^\circ$ across the three widths, and its standard deviation
overlaps both the 200 and 400~nm values. We therefore regard the
thickness dependence as a weak trend rather than an established scaling.
This trend is also opposite to that predicted by radiation loss alone,
which we attribute to the bend design: the curvature profile was
optimized for the 200~nm core, and for thicker cores the mode profile
changes, so the same geometry is no longer optimal.

\begin{table*}[t]
\centering
\caption{State-of-the-Art SiN Visible-$\lambda$ Topology-Optimized Bend Losses ($\lambda$ = 450 nm)}
\label{tab:optimal_bends}
\setlength{\tabcolsep}{4pt}
\renewcommand{\arraystretch}{1.2}
\begin{threeparttable}
\begin{tabular}{ccccccccccc}
\toprule
$\lambda$ (nm) & Mode & Deposition& \makecell{Width\\(nm)} & \makecell{Thickness\\(nm)} &
\makecell{SiN\\Ref. Index} & \makecell{SiO$_2$\\Ref. Index} & \makecell{SiN Confinement\\Factor ($\Gamma_{SiN}$)} &
\makecell{Radius\\($\mu$m)} &\makecell{Loss\\(dB/90$^\circ$)} &\makecell{$R^2$}\\
\midrule
450 [this work] & TE & D-PECVD & 500 & 200 & 1.883 & 1.551 & N/A$^\dagger$ & 1.5 (Optimized) & 0.0034 & 0.67 \\
450 [this work] & TE & D-PECVD & 550 & 200 & 1.883 & 1.551 & N/A$^\dagger$ & 1.5 (Optimized) & 0.0039 & 0.95 \\
450 [this work] & TE & D-PECVD & 600 & 200 & 1.883 & 1.551 & N/A$^\dagger$ & 1.5 (Optimized) & 0.0034 & 0.87 \\
450 [this work] & TE & D-PECVD & 500 & 300 & 1.883 & 1.551 & N/A$^\dagger$ & 1.5 (Optimized) & 0.0057 & 0.75\\
450 [this work] & TE & D-PECVD & 550 & 300 & 1.883 & 1.551 & N/A$^\dagger$ & 1.5 (Optimized) & 0.0041 & 0.42 \\
450 [this work] & TE & D-PECVD & 600 & 300 & 1.883 & 1.551 & N/A$^\dagger$ & 1.5 (Optimized) & 0.0022 & 0.36 \\
450 [this work] & TE & D-PECVD & 500 & 400 & 1.883 & 1.551 & N/A$^\dagger$ & 1.5 (Optimized) & 0.0054 & 0.95 \\
450 [this work] & TE & D-PECVD & 550 & 400 & 1.883 & 1.551 & N/A$^\dagger$ & 1.5 (Optimized) & 0.0052 & 0.97 \\
450 [this work] & TE & D-PECVD & 600 & 400 & 1.883 & 1.551 & N/A$^\dagger$ & 1.5 (Optimized) & 0.004 & 0.94 \\
\bottomrule
\end{tabular}
\begin{tablenotes}
\footnotesize
\item[$\dagger$] N/A: Not available because curvature and width vary along propagation path.
\end{tablenotes}
\end{threeparttable}
\end{table*}

\begin{figure}[!t]
\includegraphics[width=3.5in]{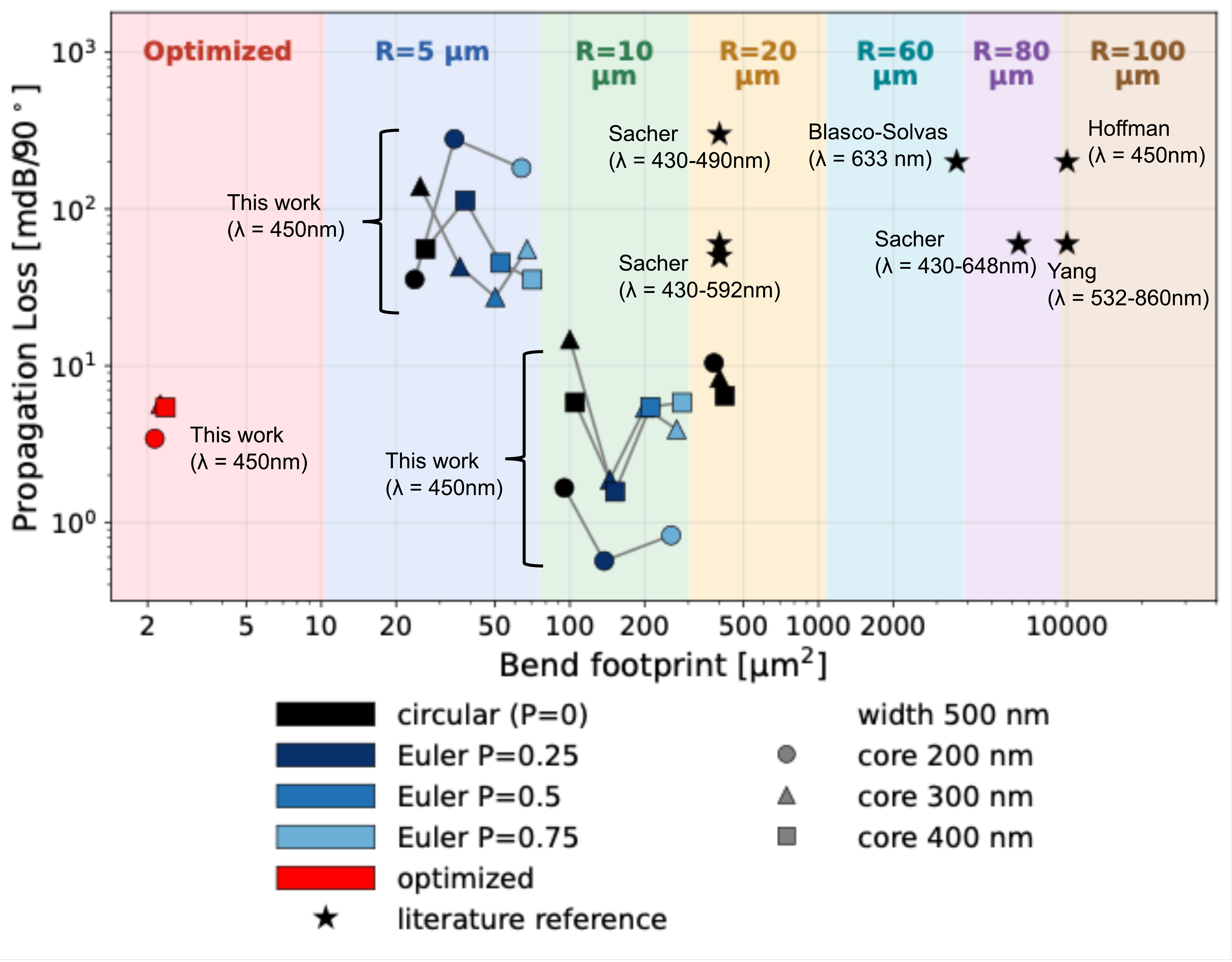}
\caption{Propagation loss per 90° bend versus bend footprint for all fabricated bend geometries at a design width of 500 nm. Colors denote the bend type (black: circular, $p$ = 0, dark to light blue: partial Euler bends with $p$ = 0.25, 0.5, and 0.75, red: optimized), and symbol shapes denote the core thickness (circles: 200 nm, triangles: 300 nm, squares: 400 nm). The shaded bands group the designs by bend radius R, where R is the radius of the circular section and, for the Euler bends, the minimum radius of curvature. Gray lines connect designs that share the same radius and core thickness, in order of increasing $p$. Black stars are literature values for silicon nitride bends at visible wavelengths\cite{Sacher2019_OE,Blasco2024_JLT,hoffman2016lowloss,10691934}.}
\label{Fig_allbend}
\end{figure}

Fig.~\ref{Fig_allbend} consolidates the entire bend-loss dataset onto a
single loss-versus-footprint trade-off plot, the figure of merit that ultimately
governs routing density in a visible-$\lambda$ PIC. Loss per
$90^\circ$ bend is plotted against bend footprint (both axes logarithmic) for
every fabricated geometry at a 500~nm design width (750 and 1000 nm design widths are in Supplementary Note V), with shaded bands grouping
the designs by characteristic radius from the inverse-designed optimized
bend ($\approx\!2~\mu\mathrm{m}^2$) through circular and Euler radii of
$R = 5$, 10, 20, 60, 80, and 100~$\mu$m; marker color encodes bend type
(circular $p=0$; Euler $p = 0.25$, 0.5, 0.75; optimized) and marker shape encodes
core thickness (200, 300, 400~nm). Two trends dominate. First, within each radius
band the loss is strongly footprint-limited: circular and Euler bends only reach
the sub-$10^{-2}$~dB/$90^\circ$ regime once the footprint exceeds
$\sim\!100~\mu\mathrm{m}^2$ ($R \geq 10~\mu$m), and the literature reference
points (black stars; Sacher~\cite{Sacher2019_OE}, Blasco-Solvas~\cite{Blasco2024_JLT},
Hoffman~\cite{hoffman2016lowloss}, and Yang~\cite{10691934}) cluster at
$10^{2}$--$10^{3}~\mu\mathrm{m}^2$ and $\sim\!10^{2}$~mdB/$90^\circ$ despite
spanning a range of platforms and wavelengths. Second, and most significantly,
the topology-optimized bend breaks this trade-off: it delivers a loss of only
3--5~mdB/$90^\circ$ (Table~\ref{tab:optimal_bends}: 0.0034~dB/$90^\circ$ at a
200~nm core and 500~nm width) at a footprint of $\approx\!2~\mu\mathrm{m}^2$---a
roughly $45\times$ footprint reduction relative to the $R = 10~\mu$m
circular/Euler designs of comparable loss, and more than two orders of
magnitude smaller than the literature bends while remaining within a factor of a
few of their loss. The optimized point therefore sits alone in the lower-left
corner of the loss--footprint plane, quantitatively establishing that inverse
design decouples compactness from excess loss and enabling the dense,
small-radius routing that fixed-curvature circular and Euler bends cannot provide
at this index contrast.

\section{Advanced Passives}
\begin{figure}[!t]
\centering
\includegraphics[width=3.5in]{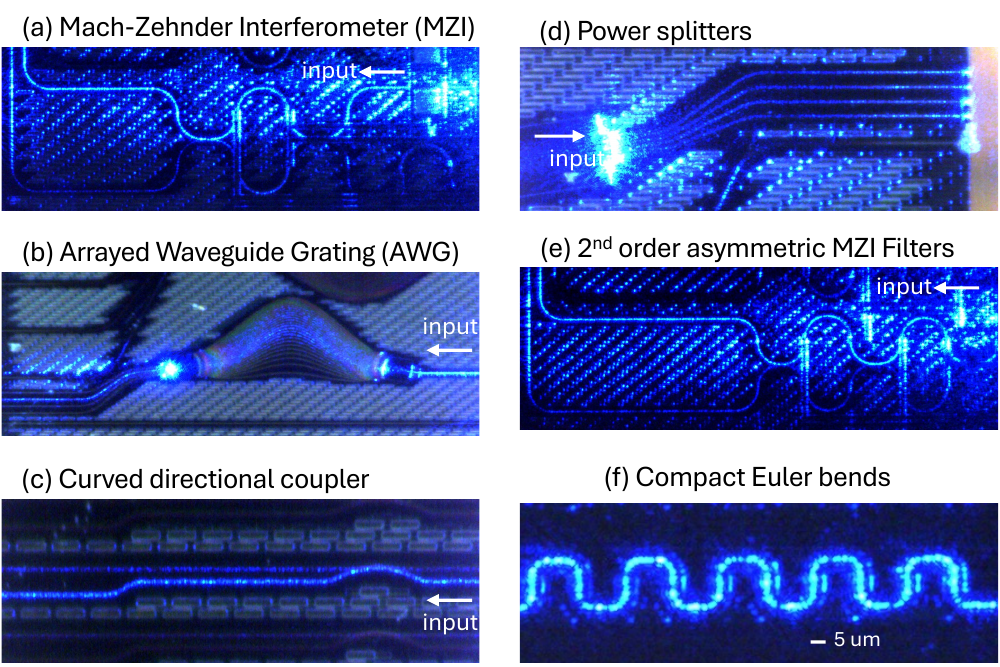}
\caption{Guiding of $\lambda$ = 450 nm laser light for various advanced passive devices: (a) MZI, (b) arrayed waveguide grating (AWG), (c) curved directional couplers, (d) power splitters, (e) $2^{nd}$ order asymmetric MZI filters, and (f) compact Euler bends.}
\label{Fig_AdvPassives}
\end{figure}

Having established low-loss straight waveguides and compact bends, Fig.~\ref{Fig_AdvPassives} demonstrates that the SiN$_x$:D/SiO$_y$:D platform supports the broader library of passive building blocks required for functional visible-$\lambda$ PICs. Panels (a)--(e) are top-view micrographs of $\lambda = 450$~nm laser light propagating through representative devices: (a) a Mach--Zehnder interferometer (MZI), (b) an arrayed waveguide grating (AWG), (c) a curved directional coupler, (d) $1\times 4$ power splitters, and (e) a second-order asymmetric-MZI filter. Panel (f) shows a cascade of the compact Euler bends described in Section III, where the guided light remains confined through successive 90° turns, providing a direct visual counterpart to the cutback results of Fig.~\ref{Fig_contour_candE}. The uniform
out-of-plane scatter along each waveguide, together with clean light transfer through the splitting, coupling, and interferometric sections, confirms that the mode is well guided through both straight and curved features and that the directional couplers and multimode-interference/splitter regions divide power as designed rather than radiating it at the junctions. Taken together, these devices span the two functional classes most demanding of the platform: phase-sensitive elements (the MZI, AWG, and asymmetric-MZI filter), whose performance depends on the low phase-error and thickness-controlled effective-index uniformity of the deposited films ~\cite{Markham2025_APL}, and power-routing elements (the directional coupler and splitter), which rely on the tight modal confinement that suppresses inter-waveguide crosstalk. Broadband measurements are not possible at this time due to the lack of tunable lasers and broadband sources at $\lambda$ = 450 nm. The successful operation of these devices at 450~nm establishes that the low-temperature deuterated process is not limited to test structures but can realize the (de-)multiplexers, filters, and splitters needed for dense, BEOL-compatible visible-wavelength photonic circuits.


\section{Conclusion}
\label{sec:conclusion}

In summary, we have investigated compact waveguide bends for visible PICs, comparing circular, Euler, and inverse-designed $90^\circ$ bends at $\lambda = 405$--505~nm on a low-temperature ($T \leq 300\,^\circ$C), BEOL-compatible deuterated silicon nitride and oxide (SiN$_x$:D--SiO$_y$:D) platform. On this platform, straight waveguides with high-confinement ($\Gamma_\mathrm{SiN} \approx$~0.87), 200-nm- thick cores exhibit TE propagation losses of 1.76--3.78~dB/cm over $\lambda$ = 405--505~nm, well below the 3--8\,dB/cm typical of high-confinement standard PECVD nitride~\cite{Shin:26,Rabbani:26}. These losses provide the baseline against which bend loss is evaluated.
Among the three bend families, a fabrication-aware inverse-designed $90^\circ$ bend at $R = 1.5~\mu$m achieved a measured loss of 0.0034~dB/$90^\circ$ with a footprint of $\approx\!2~\mu\mathrm{m}^2$, corresponding to a $\sim\!45\times$ footprint reduction relative to circular and
Euler designs of comparable loss. This result establishes that inverse design decouples
compactness from excess loss in this high-index-contrast regime. Complementing these compact bends, simulations show the increased modal confinement at $\lambda = 450$~nm ($A_\mathrm{eff} = 0.082~\mu\mathrm{m}^2$) suppresses inter-waveguide crosstalk below $-100$~dB at a 1~$\mu$m pitch, allowing both the area consumed by each turn and the lateral pitch of the straight sections to be reduced. Finally, we
demonstrated guiding at $\lambda = 450$~nm through a library of advanced passive
building blocks, including Mach--Zehnder interferometers, arrayed waveguide gratings, directional couplers, power splitters, and higher-order MZI filters, confirming
that the process supports both phase-sensitive and power-routing functions
required for functional circuits. Together, these results establish
inverse-designed bends on low-temperature SiN$_x$:D--SiO$_y$:D as a route to dense, BEOL-compatible visible-$\lambda$ PICs, and position the platform
for heterogeneous integration with GaN active devices---lasers, modulators, and
photodetectors---toward fully integrated visible-wavelength systems for AMO,
quantum, and biosensing applications. Future work will target the residual
450 nm localized loss channel, broadband characterization of the passive
components as tunable visible sources mature, and demonstration of
active--passive integration on this platform.

\bibliographystyle{IEEEtran}
\bibliography{Bibliography}

\newpage

 




\vfill

\end{document}